\documentclass[aps,prb,twocolumn,superscriptaddress]{revtex4-2}
\usepackage{amsmath, amssymb,  graphicx,bbm}

\usepackage[colorlinks=true ,urlcolor=blue,urlbordercolor={0 1 1}]{hyperref}

\usepackage{color}
\usepackage{xcolor}
\usepackage{braket}
\usepackage{natbib}
\usepackage[utf8]{inputenc}
\usepackage{bm}
\usepackage{verbatim}
\usepackage{graphicx}
\usepackage{amsmath}
\usepackage{color}
\usepackage{float}
\usepackage{bbm}
\usepackage{amssymb}
\usepackage{slashed}
\usepackage{wasysym,bm,bbm,dsfont,braket}
\usepackage{orcidlink}

\begin{document}

\title{Tripartite entanglement for two-dimensional gapless fermions}

\author{Hui Yang
\orcidlink{0000-0002-7910-9273
}}
\affiliation{%
Department of Physics and Astronomy, University of Pittsburgh, Pittsburgh, PA 15213, USA
}
\author{Girgis Falstin \orcidlink{0009-0008-2403-8587}}
\affiliation{%
Department of Physics and Astronomy, University of Pittsburgh, Pittsburgh, PA 15213, USA
}
\author{Zhehao Dai \orcidlink{0000-0002-3789-5683}}
\email{daizhehao@pitt.edu}
\affiliation{%
Department of Physics and Astronomy, University of Pittsburgh, Pittsburgh, PA 15213, USA
}%

\begin{abstract}
In this work, we study the Markov gap and related measures of tripartite entanglement in 2D gapless fermion systems with Dirac cones, quadratic band touchings (QBTs), or Fermi surfaces.
We consider two types of geometries: 2D space divided into three parallel strips or three wedges that meet at a T junction.
We show that in both geometries tripartite entanglement faithfully detects the number of gapless modes and the universality class of each free-fermion system.
In the strip geometry, the Markov gap is a universal function of the aspect ratio $L_y/L_x$ for both Dirac fermions and QBTs.
In the T-junction geometry, the Markov gap scales logarithmically with system size for both Dirac fermions and QBTs, in analogy to the logarithmic scaling of bipartite entanglement in a (1+1)-dimensional conformal field theory.
In the presence of a Fermi surface, tripartite entanglement scales linearly with system size, consistent with $O(L)$ gapless modes on the Fermi surface.
\end{abstract}

\maketitle

\section{Introduction}

Quantum entanglement is a fundamental concept and a useful tool for detecting universal physics in condensed matter systems~\cite{tam2022fermi}. 
For topologically ordered phases, the constant correction to the area law reveals topological invariants~\cite{KitaevPreskill2006,LevinWen2006}. 
For ground states in (1+1)-dimensional conformal field theory (CFT), the logarithmic violation of the area law reveals the central charge~\cite{CalabreseCardy2004}. A similar logarithmic violation appears in metals with a Fermi surface in higher dimensions~\cite{gioev2006entanglement,swingle2010entanglement}. In these gapless states, the scaling of entropy detects gapless degrees of freedom.
However, for gapless states in two \textit{spatial} dimensions (2D) with a finite number of gapless modes, corrections to the area law are subleading. One example is an additive $-O(\log(L))$ term from sharp corners in a CFT~\cite{Casini2007,casini2009entanglement,bueno2015universality}, where $L$ is the linear size of the system and the dominant contribution is $O(L)$~\cite{barthel2006entanglement}. This limitation motivates us to investigate whether tripartite entanglement, the entanglement of three parties sharing a pure state, can better detect the number of gapless modes in 2D.

Several measures have been proposed to capture tripartite entanglement, including polynomial invariants~\cite{Grassl1998,Carrozza2026}, the multi-entropy~\cite{Gadde:2022cqi,liu2025multientropy,sohal2026symmetry} (and genuine multi-entropy~\cite{Iizuka2025,Akella2026,camargo2026gaussian}), entanglement negativity~\cite{VidalWerner2002,SohalRyu2023,eisler2016negativity}, and the Markov gap~\cite{zou2021universal}. Here we focus on the Markov gap, $h(A{:}B)=S_R(A{:}B)-I(A{:}B)$, where $I(A{:}B)$ is the mutual information and the reflected entropy $S_R(A{:}B)$ is the entanglement entropy of $A\bar{A}$ in the canonical purification $\ket{\sqrt{\rho_{AB}}}$ of $\rho_{AB}$ (see Sec.~\ref{sec:markovgap}). The Markov gap is nonnegative and vanishes if and only if the state decomposes into a direct sum of triangle states—states with purely bipartite entanglement within each sector and at most GHZ-type correlations across sectors~\cite{zou2021universal}. 
For a 1D ring divided into three segments $A$, $B$, and $C$, $h(A:B) = 0$ for a gapped ground state of a local Hamiltonian and $h(A:B) = \tfrac c3\log(2)$ for a CFT ground state with central charge $c$~\cite{zou2021universal}.
For a 2D gapped state with three regions $A$, $B$, and $C$ meeting at a T junction, $h(A:B)$ is a nonuniversal constant~\cite{siva2022ungappable,liu2024chiral}.
In a topological state with ungappable edge modes, subtracting nonuniversal local contributions near the junction allows one to measure $h_{IR}(A:B)=\frac{c}{3}\log 2$, where $c=c_L+c_R$ is the minimal total central charge of the edge theory~\cite{siva2022ungappable,Liu2022Vertex}. 
Unlike topological entropy, the Markov gap detects topological order with ungappable edge modes.
In the next section, we explain how the Markov gap can be understood as a replica limit of polynomial invariants and is closely related to the R\'enyi-2 genuine multi-entropy. These tripartite entanglement measures share several properties.

\begin{figure}[htb]
    \centering
    \includegraphics[width=0.9\linewidth]{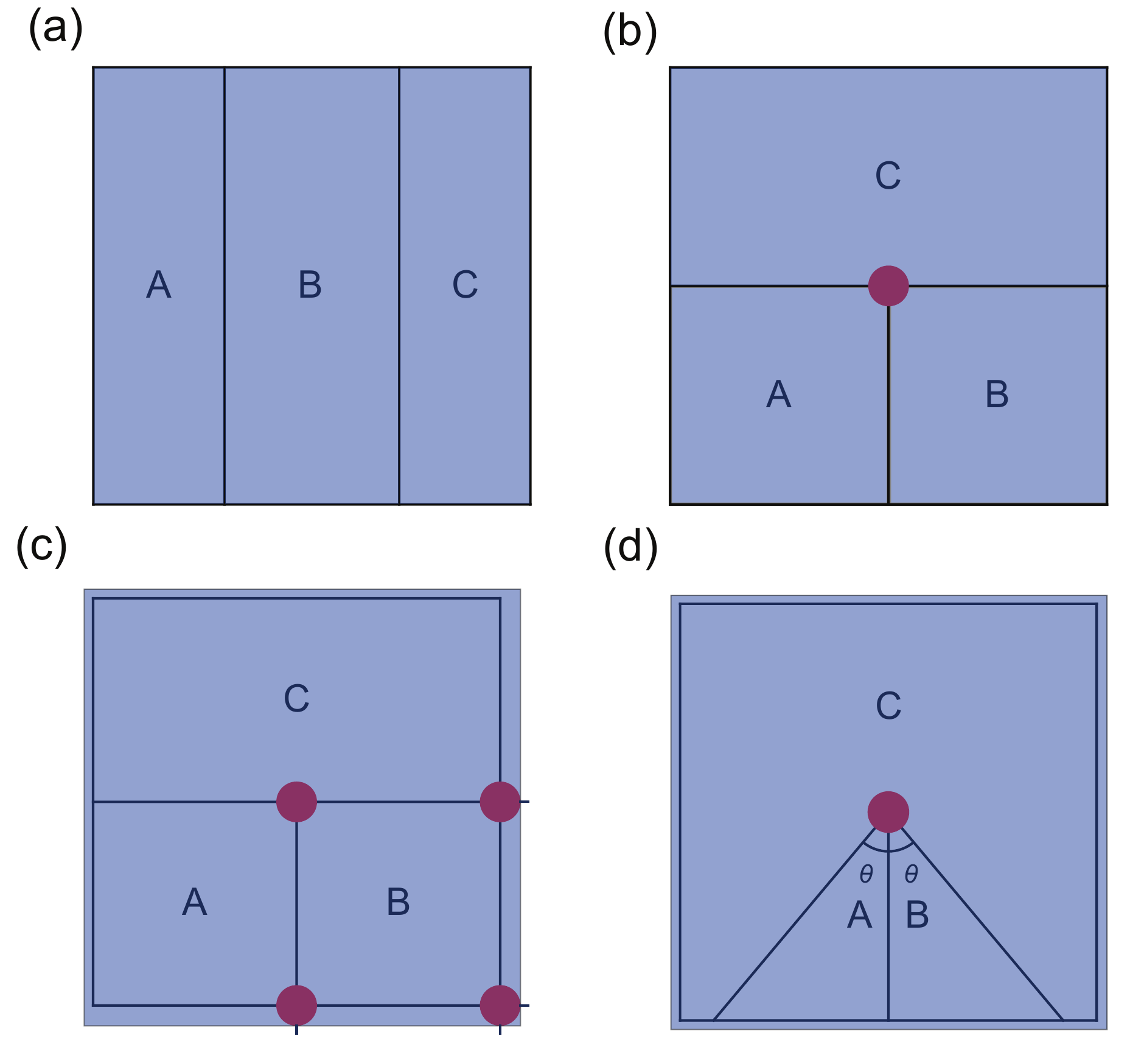}
    \caption{Different partitions of the 2D system: (a)~strip geometry, (b)~$90^\circ$ T junction, (c)~periodic boundary conditions with four T junctions, and (d)~open boundary conditions with varying angles at the junction. Red dots mark the junctions in each case.}
    \label{fig:tripartition}
\end{figure}

In this work, we explore properties of the Markov gap and related tripartite entanglement measures in the presence of gapless bulk modes.
We study three representative 2D gapless fermionic theories: a Dirac cone, a quadratic band touching (QBT), and a Fermi surface. These states differ in their low-energy density of states, Berry phase, and number of gapless modes, making them ideal testbeds for tripartite entanglement. We analyze two types of geometry: vertical strips [Fig.~\ref{fig:tripartition}(a)], where translation invariance allows us to decompose the 2D system into 1D channels labeled by the momentum in the $y$ direction, and T junctions with different angles and boundary conditions [Fig.~\ref{fig:tripartition}(b, c, d)].
We combine field-theoretic arguments with numerical calculations for free-fermion systems to derive universal features of tripartite entanglement.
Our main results are listed below.
\begin{enumerate}
\item \textbf{Dirac cone and quadratic band touching, strips:} The Markov gap for three vertical strips is a universal function of the aspect ratio $L_y/L_x$. It is linear when $L_y/L_x$ is large and approaches the corresponding 1D result when $L_y/L_x$ is small. The functional form differs between the Dirac cone and the quadratic band touching.
\item \textbf{Dirac cone and quadratic band touching, T-junction:} The Markov gaps $h(A:B)$ and $h(A:C)$ for three regions separated by a T junction scale as $a(\theta)\log(L/\epsilon)+O(1)$. $a(\theta)$ is a universal coefficient that depends on the universality class and the angles at the junction but is independent of other parameters; it diverges as $1/\theta$ for small $\theta$.
\item \textbf{Fermi surface:} The Markov gap scales linearly with $L$ in both geometries, reflecting the $O(L)$ number of gapless modes on the Fermi surface. The coefficient of the linear term can be computed exactly for both strips and T junctions as an integral over the Fermi surface.
\end{enumerate}

The results for the R\'enyi-2 genuine multi-entropy are qualitatively the same, with different scaling coefficients.

\section{Markov gap and related tripartite entanglement measures}\label{sec:markovgap}

We divide 2D space into three regions, $A$, $B$, and $C$, and consider the tripartite entanglement of a pure state $\ket{\psi}$. 
The mutual information is defined as $I(A:B)=S(A)+S(B)-S(AB)$, where $S(X)=-\text{Tr}\,\rho_X\log\rho_X$ denotes the von Neumann entropy of subsystem $X$.
The reflected entropy is defined through the canonical purification of the reduced density matrix $\rho_{AB}$~\cite{dutta2021canonical}: $\ket{\sqrt{\rho_{AB}}}_{A\bar{A}B\bar{B}}$, which is the vectorization of $\sqrt{\rho_{AB}}$. The reflected entropy is the von Neumann entropy of $A\bar{A}$ in this state, $S_R(A:B)=S(A\bar{A})_{\sqrt{\rho_{AB}}}$.
The Markov gap is then defined as $h(A:B)=S_R(A:B)-I(A:B)$~\cite{zou2021universal,Hayden2021}.
This subtraction removes contributions from entangled pairs shared by two subsystems~\cite{gaudin2026crystal}.
More precisely, it was shown that $h(A:B)\ge 0$ and $h(A:B) = 0$ if and only if $\ket{\psi}$ is a direct sum of triangle states~\cite{zou2021universal}.

\subsection{Free-fermion method}

We now review how to compute the Markov gap in free-fermion systems.
Consider the Gaussian ground state of a quadratic fermionic Hamiltonian.
This state is completely characterized by the two-point correlation matrix~\cite{Peschel2003}
\begin{align}
    C_{ij}=\langle c_i^\dagger c_j\rangle.
\end{align}
Restricting $C$ to sites $i,j\in A$ gives the subsystem correlation matrix $C_A$, which determines the von Neumann entropy of region $A$ as
\begin{align}
    S(A)=-\mathrm{Tr}\left[C_A\log C_A+(I-C_A)\log(I-C_A)\right].
\end{align}
Applying the same formula to $B$ and $AB$ yields $S(B)$, $S(AB)$, and therefore the mutual information $I(A:B)$.

To compute the reflected entropy, we construct the canonical purification of the reduced density matrix $\rho_{AB}=\sum_i p_i\ket{\psi_i}\bra{\psi_i}$.
Mapping each bra $\bra{\psi_i}$ to a ket in a reflected Hilbert space $\mathcal{H}_{\bar{A}\bar{B}}$ turns the operator $\sqrt{\rho_{AB}}$ into the pure state
\begin{align}
    \ket{\sqrt{\rho_{AB}}}_{AB\bar{A}\bar{B}}=\sum_i\sqrt{p_i}\,\ket{\psi_i}_{AB}\otimes J\ket{\psi_i}_{\bar{A}\bar{B}},
\end{align}
where $J:\mathcal{H}_{AB}\to\mathcal{H}_{\bar{A}\bar{B}}$ is an antiunitary map that respects the factorization into $A$ and $B$.
This state satisfies $\mathrm{Tr}_{\bar{A}\bar{B}}\ket{\sqrt{\rho_{AB}}}\bra{\sqrt{\rho_{AB}}}=\rho_{AB}$.
Any two valid choices of $J$ differ only by unitaries acting separately on $\bar{A}$ and $\bar{B}$, leaving the reflected entropy unchanged. 
For Gaussian states, we choose $J$ to act as a particle-hole transformation in the occupation-number basis, $J\ket{\{n_i\}}=\ket{\{1-n_i\}}$.
This choice keeps the purified state Gaussian and particle-number conserving, allowing us to compute the reflected entropy within the correlation-matrix formalism.
In terms of the correlation matrix $C_{AB}$ restricted to $AB$, the canonical purification has the correlation matrix~\cite{BuenoCasini2020,berthiere2023correlations}
\begin{align}
    C_R=\begin{pmatrix}
        C_{AB}&\sqrt{C_{AB}(I-C_{AB})}\\
        \sqrt{C_{AB}(I-C_{AB})}&I-C_{AB}
    \end{pmatrix},
\end{align}
where the off-diagonal blocks encode correlations between $AB$ and its reflected copy $\bar{A}\bar{B}$.
Direct multiplication confirms that $C_R^2=C_R$, as required for a pure Gaussian state.
Restricting $C_R$ to $A\bar{A}$ and applying the same entropy formula yields the reflected entropy $S_R(A:B)$, which combines with $I(A:B)$ to give the Markov gap $h(A:B)$.

\subsection{Field-theoretic perspective}
\label{sec:field-theory-markov-gap}

We now review the Euclidean path-integral formalism for computing entanglement measures in field theory and use it to derive the universal properties of the Markov gap and related tripartite measures. In field theory, bipartite and tripartite entanglement measures arise from various replica limits of the partition functions on replica manifolds~\cite{CalabreseCardy2004,Gadde:2022cqi,Penington2023,dutta2021canonical}. We shall take a detour to review the path-integral formulation of polynomial invariants and multi-entropy and then discuss how to take the replica limit to get the Markov gap.

\begin{figure}[t]
  \centering
  \includegraphics[width=\columnwidth]
  {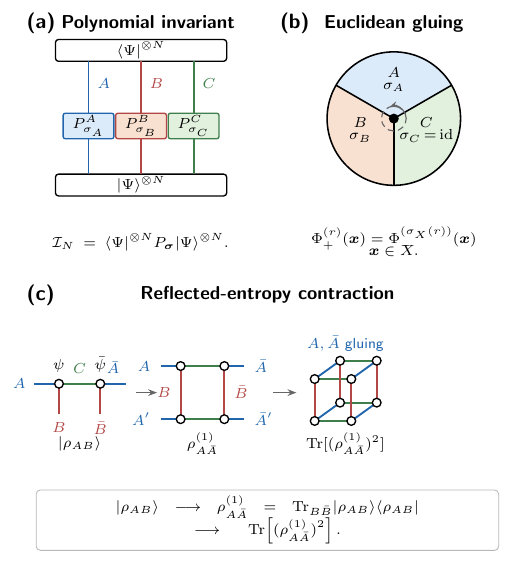}
  \caption{Replica representation of polynomial invariants related to the Markov gap. (a) Polynomial invariant: $N$ copies of $\ket{\Psi}$ and $\bra{\Psi}$ are contracted with the copy permutation $\sigma_X$ in region $X=A,B,C$. (b) The same contraction as a Euclidean path integral, with three twist defect lines $\sigma_A^{-1}\sigma_B$, $\sigma_B^{-1}\sigma_C$, $\sigma_C^{-1}\sigma_A$ on the $\tau=0$ plane. We set $\sigma_C = id.$ by relabeling. (c) The polynomial invariant that gives the R\'enyi-2 multientropy and a R\'enyi version of the reflected entropy.}
  \label{fig:replica-field-theory}
\end{figure}

Consider $N$ copies of a tripartite pure state $\ket{\Psi}$. Contracting the indices of each region $X=A,B,C$ among the copies according to a permutation $\sigma_X\in S_N$ defines a polynomial invariant~\cite{Gadde:2022cqi,gadde2025invariants,czech2026group} [Fig.~\ref{fig:replica-field-theory}(a)],
\begin{equation}
  \mathcal I_N(\boldsymbol\sigma)
  =\frac{\langle\Psi\rvert^{\otimes N}P_{\boldsymbol\sigma}\lvert\Psi\rangle^{\otimes N}}
  {\langle\Psi\vert\Psi\rangle^N},\qquad
  P_{\boldsymbol\sigma}=\bigotimes_{X=A,B,C}P^{X}_{\sigma_X},
  \label{eq:replica-polynomial-invariant}
\end{equation}
where $P^X_{\sigma_X}$ permutes the $N$ copies in region $X$~\cite{zang2026twist} and $\boldsymbol\sigma=(\sigma_A,\sigma_B,\sigma_C)$. 
These polynomial invariants are invariant under local unitaries, so we call them entanglement measures.
Different choices of $\boldsymbol\sigma$ yield different entanglement measures~\cite{melnikov2026signals}. 
For example, taking $\boldsymbol\sigma=(g_n,\mathrm{id},\mathrm{id})$, with $g_n$ a cyclic permutation of $n$ copies, gives $\mathrm{Tr}\,\rho_A^n$ and hence the R\'enyi entropy $S_n(A)=\frac{1}{1-n}\log\mathcal I_n(g_n,\mathrm{id},\mathrm{id})$. The R\'enyi multi-entropy uses $N=n^2$ copies arranged
on an $n\times n$ grid, with $g_A^{(n)}$ and $g_B^{(n)}$
cyclically shifting the copies along the two grid directions~\cite{harper2024low,tasuki2026riemann}:
\begin{align}\label{eq:multi-entropy}
  S_n^{(3)}(A{:}B{:}C)
  =&
  \frac{1}{n(1-n)}
  \log\mathcal I_{n^2}
  \left(g_A^{(n)},g_B^{(n)},\mathrm{id}\right),\nonumber\\
  S^{(3)}=&\lim_{n\to1}S_n^{(3)}.
\end{align}

Polynomial invariants admit a direct path-integral representation~\cite{delzotto2026bordism}. The bra and ket correspond to the path integrals over the lower ($\tau<0$) and upper ($\tau>0$) halves of spacetime. The contraction in Eq.~\eqref{eq:replica-polynomial-invariant} glues the upper half of each copy to the lower half of another across the $\tau=0$ slice according to $\sigma_X$ in each region $X$ [Fig.~\ref{fig:replica-field-theory}(b)]. This gluing defines a replica manifold $\mathcal M_{\boldsymbol\sigma}$, and
\begin{equation}
  \mathcal I_N(\boldsymbol\sigma)=\frac{Z[\mathcal M_{\boldsymbol\sigma}]}{Z[\mathcal M]^N},
  \label{eq:replica-partition-function}
\end{equation}
where $Z[\mathcal M]$ is the partition function of a single copy. For a free Dirac fermion, $Z[\mathcal M_{\boldsymbol\sigma}]$ is a fermion determinant on $\mathcal M_{\boldsymbol\sigma}$ with the spin structure inherited from the gluing, so $\mathcal I_N(\boldsymbol\sigma)$ reduces to a ratio of determinants.
Viewing the same construction in the $N$-copy tensor-product theory on a single flat spacetime $\mathcal M$ provides a defect interpretation. In each region $X$, the gluing across $\tau=0$ acts as a branch cut labeled by $\sigma_X$. Along the one-dimensional entangling boundary separating two adjacent regions $X$ and $Y$ at $\tau=0$, the branch-cut permutation jumps from $\sigma_X$ to $\sigma_Y$, creating a codimension-2 \emph{twist defect line}~\cite{hung2014twist} labeled by the relative permutation $\sigma_X^{-1}\sigma_Y$. Transporting a local field around this defect line maps it from replica $r$ to replica $\sigma_X^{-1}\sigma_Y(r)$. Thus $\mathcal I_N(\boldsymbol\sigma)$ is a correlation function of twist defect lines. There are three defect lines in the vicinity of a T junction. 

In a scale-invariant theory such as the free Dirac fermion, radial quantization evaluates these partition functions near the junction~\cite{Cuomo2024}. Placing the junction at the origin of Euclidean spacetime in spherical coordinates $(r,\Omega)$, the Weyl transformation
\begin{equation}
  ds^2=dr^2+r^2d\Omega^2=r^2\left(dt^2+d\Omega^2\right),\qquad t=\log r,
  \label{eq:radial-weyl}
\end{equation}
maps the annulus $\epsilon<r<L$ (with UV cutoff $\epsilon$ and linear region size $L$) to a segment of length $\log(L/\epsilon)$ of the cylinder $\mathbb R\times S^2$. Under this map, the $\tau=0$ slice becomes the equator of $S^2$, partitioned into three arcs of lengths $\theta_A$, $\theta_B$, and $\theta_C$ ($\theta_A+\theta_B+\theta_C=2\pi$) equal to the opening angles at the junction, $\boldsymbol{\theta} = (\theta_A, \theta_B, \theta_C)$. 
We can quantize the theory on the $N$-sheeted cover $\Sigma_{\boldsymbol\sigma,\boldsymbol\theta}$ containing the three twist defects; the dilatation operator $D_{\boldsymbol\sigma,\boldsymbol\theta}$ serves as the Hamiltonian.
The polynomial invariant takes the form
\begin{equation}
  \mathcal I_N(\boldsymbol\sigma)\simeq\bra{B_L}e^{-\log(L/\epsilon)\,D_{\boldsymbol\sigma}}\ket{B_\epsilon}
  \simeq c_{\boldsymbol\sigma, \boldsymbol\theta}\left(\frac{\epsilon}{L}\right)^{\Delta(\boldsymbol\sigma, \boldsymbol\theta)},
  \label{eq:radial-quantization}
\end{equation}
where $\ket{B_\epsilon}$ and $\ket{B_L}$ encode the UV and IR boundaries of the cylinder. For $L\gg\epsilon$, the ground state of $D_{\boldsymbol\sigma,\boldsymbol\theta}$ dominates up to powers of $\epsilon/L$. Its energy $\Delta(\boldsymbol\sigma,\boldsymbol\theta)$ is the scaling dimension of the defect junction, while $c_{\boldsymbol\sigma,\boldsymbol\theta}$ is a non-universal prefactor. Because the vacuum on $S^2$ has zero energy, the normalization $Z[\mathcal M]^N$ drops out; in Eq.~\eqref{eq:radial-quantization} we have also omitted non-universal terms proportional to the defect lengths. 
Consequently, every entanglement quantity built from $\log\mathcal I_N(\boldsymbol\sigma)$ acquires a universal $\Delta(\boldsymbol\sigma,\boldsymbol\theta)\log(L/\epsilon)$ term. For instance, the R\'enyi entropy of $A$ contains the familiar bipartite corner logarithm $\frac{\Delta(g_n,\mathrm{id},\mathrm{id},\boldsymbol\theta)}{n-1}\log\frac{L}{\epsilon}$, and the R\'enyi multi-entropy in Eq.~\eqref{eq:multi-entropy} contains $\Delta\big(g_A^{(n)},g_B^{(n)},\mathrm{id},\boldsymbol\theta\big)\log\frac{L}{\epsilon}$~\cite{Ma2026}. Furthermore, when an opening angle $\theta$ becomes small, two twist defects on the equator approach each other at angular separation $\theta$. In this narrow-wedge limit, the junction dimension—and hence the logarithmic coefficient—diverges as $1/\theta$, mirroring the well-known small-angle $1/\theta$ divergence of the bipartite corner entanglement entropy~\cite{boudreault2022rk} (see Appendix~\ref{app:small-angle}).

To isolate genuine tripartite correlations from bipartite entanglement, one defines the R\'enyi genuine multi-entropy~\cite{Iizuka2025,iizuka2026junction} in terms of the multi-entropy and single-region R\'enyi entropies as
\begin{equation}
  G_n^{(3)}(A{:}B{:}C) = S_n^{(3)}(A{:}B{:}C) - \frac{1}{2}\left[S_n(A) + S_n(B) + S_n(C)\right],
  \label{eq:genuine-multi-entropy}
\end{equation}
with $G^{(3)} = \lim_{n\to 1} G_n^{(3)}$, which vanishes on every tensor-product triangle state. The replica Markov gap $h_{m,n}(A{:}B) = S_R^{(m,n)}(A{:}B) - I_n(A{:}B)$ likewise removes all bipartite contributions and is specified directly by its replica permutations. Fixing $\sigma_C = \mathrm{id}$ using replica-relabeling invariance, the entropies $S_n(A)$, $S_n(B)$, and $S_n(AB)$ in $I_n(A{:}B)$ correspond to the cyclic gluings $(g_n,\mathrm{id},\mathrm{id})$, $(\mathrm{id},g_n,\mathrm{id})$, and $(g_n,g_n,\mathrm{id})$ on $n$ copies. For the $(m,n)$-R\'enyi reflected entropy $S_R^{(m,n)}(A{:}B)$, we take $n$ blocks of an even number $m$ of copies representing $\rho_{AB}^{m/2}$ and glue them cyclically along $A\bar A$ [Fig.~\ref{fig:replica-field-theory}(c)]. This yields the gluing $\boldsymbol g_R = (g_A,g_B,\mathrm{id})$ on $mn$ copies---where $g_A$ and $g_B$ each consist of $n$ cycles of length $m$, while $g_A^{-1}g_B$ contains two cycles of length $n$ and $n(m-2)$ fixed points---normalized by $n$ copies of the cyclic gluing $(g_m,g_m,\mathrm{id})$ for $\mathrm{Tr}\,\rho_{AB}^m$. At $m=n=2$, $\boldsymbol g_R$ is equivalent up to relabeling to the $2\times 2$ multi-entropy gluing~\cite{BerthiereGaudin2026}, so $h_{2,2}(A{:}B) = 2G_2^{(3)}(A{:}B{:}C)$~\cite{iizuka2025multipartite}.

Analytically continuing $m\to 1$ at fixed $n$ and then taking $n\to 1$ yields the Markov gap $h(A{:}B)$. Because bipartite contributions cancel in this combination, the non-universal terms proportional to the lengths of the twist defect lines drop out, and radial quantization [Eq.~\eqref{eq:radial-quantization}] leaves only the junction scaling dimensions $\Delta(\boldsymbol\sigma)$:
\begin{equation}
  h(A{:}B) = a_h(\theta_A,\theta_B,\theta_C)\log\frac{L}{\epsilon} + O(1).
  \label{eq:markov-gap-log-scaling}
\end{equation}
The logarithmic dependence on $L$ arises directly from radial evolution between the UV cutoff $\epsilon$ and the IR scale $L$, while the universal coefficient $a_h(\theta_A,\theta_B,\theta_C)$ is set by the corresponding replica limit of the junction scaling dimensions $\Delta(\boldsymbol\sigma)$ and depends on the opening angles through the positions of the three permutation defects on the equator of $S^2$. For a free Dirac fermion, each $\Delta(\boldsymbol\sigma)$ reduces to the ground-state energy on the branched cover $\Sigma_{\boldsymbol\sigma}$ with the inherited spin structure. In Sec.~\ref{Dirac}B, we apply Eq.~\eqref{eq:markov-gap-log-scaling} to the T-junction and compare it with correlation-matrix numerics.

\section{Markov gap of a Dirac fermion}
\label{Dirac}

We now discuss the Markov gap of a massless Dirac fermion in 2D. The low-energy Hamiltonian is 
\begin{align}
  H(k_x,k_y)=v(k_x\sigma_x+k_y\sigma_y),
  \label{eq:Dirac}
\end{align}
where $\sigma_x$ and $\sigma_y$ are Pauli matrices and $v$ is the Dirac velocity, giving the dispersion $E(k_x,k_y)=\pm|v|\sqrt{k_x^2+k_y^2}$. Below, we analyze the ground-state Markov gap in the strip and T-junction geometries and test both predictions numerically on a lattice model.

We first consider the strip geometry of Fig.~\ref{fig:tripartition}(a), with periodic boundary conditions along $x$ and periodic or antiperiodic boundary conditions along $y$. Translation invariance along $y$ allows us to decompose the 2D system into independent one-dimensional Dirac fermions labeled by $k_y=\frac{2\pi}{L_y}(n+\eta)$, where $n\in\mathbb{Z}$ and $\eta=0$ ($1/2$) for periodic (antiperiodic) boundary conditions. Each fixed-$k_y$ sector is a one-dimensional Dirac fermion with a gap $|vk_y|$ and correlation length $\xi(k_y)=1/|k_y|$~\cite{crepel2021universal}. Because $A$, $B$, and $C$ span the full length $L_y$, both $C_{AB}$ and the canonical-purification correlation matrix $C_R$ are block diagonal in $k_y$. The reduced density matrix $\rho_{AB}$ and its canonical purification therefore factorize into independent momentum sectors. Since mutual information and reflected entropy are additive across factorized sectors, the two-dimensional Markov gap is the sum over all channels~\cite{BerthiereChen2023}:
\begin{align}
  h(A:B)=\sum_{k_y}h_{1D}(k_y,L_x),
  \label{eq:h_sum}
\end{align}
where $L_x$ is the total system size in the $x$ direction.

In each one-dimensional sector, the dependence on the UV cutoff cancels~\cite{zou2021universal}.
In the thermodynamic limit, modes with large $k_y$ ($k_yL_x\gg 1$) have correlation lengths too short to mediate any tripartite entanglement. Thus we expect $h_{1D}$ to be independent of microscopic details and to be a universal function of the dimensionless ratio $L_x/\xi(k_y)=|k_y|L_x$, taking the scaling form $h_{1D}(k_y,L_x)=f(|k_y|L_x)$. 
In the massless limit ($k_yL_x\ll 1$), $f(0)=\frac{1}{3}\log 2$, matching a $c=1$ CFT~\cite{zou2021universal}. In the opposite limit $|k_y|L_x\gg 1$, the Markov gap is exponentially small, as for any gapped one-dimensional ground state~\cite{zou2021universal}. All high-momentum sectors with $|k_y|\gg 1/L_x$—including all lattice-scale modes—thus drop out, reducing Eq.~\eqref{eq:h_sum} to the following universal function of the aspect ratio $L_y/L_x$
\begin{align}
  h(A:B)=\sum_{n}f\!\left(\frac{2\pi L_x}{L_y}\,|n+\eta|\right).
  \label{eq:h_scaling}
\end{align}

We now examine the two limiting regimes of this universal scaling function.
For $L_y\gg L_x$, the momentum spacing $2\pi/L_y$ is much smaller than $1/L_x$, so many channels fall within the low-energy window $|k_y|\lesssim 1/L_x$. Replacing the sum by an integral yields
\begin{align}
  h(A:B)&\simeq\frac{L_y}{2\pi}\int_{-\infty}^{\infty}dk_y\,f(|k_y|L_x)=\mu_D\,\frac{L_y}{L_x}\\
  \mu_D&=\frac{1}{\pi}\int_0^{\infty}dz\,f(z).
\end{align}
The Markov gap thus scales linearly with the number $\sim L_y/L_x$ of effectively gapless channels and is independent of the boundary condition along $y$ at leading order. The slope $\mu_D$ is a universal constant that depends on $f(z)$ in the crossover regime, which is difficult to compute analytically.

For $L_y\ll L_x$, the momentum spacing exceeds $1/L_x$, so every sector with $k_y\neq 0$ satisfies $|k_y|L_x\gtrsim L_x/L_y\gg 1$ and contributes exponentially little. The zero mode alone governs the Markov gap: periodic boundary conditions retain the massless $k_y=0$ channel and give $h\to f(0)=\frac{1}{3}\log 2$, whereas antiperiodic boundary conditions exclude it, leaving all sectors massive and driving $h\to 0$.

Now we study the Markov gap in the T-junction geometry. 
Because the free Dirac fermion is a $(2+1)$-dimensional CFT, the Markov gap grows logarithmically, $h(A{:}B)=a_h(\theta_A,\theta_B,\theta_C)\log(L/\epsilon)+O(1)$ (Eq.~\eqref{eq:markov-gap-log-scaling}), with a universal angle-dependent coefficient $a_h$. Two general properties follow immediately: reflection symmetry of the Dirac fermion together with $h(A{:}B)=h(B{:}A)$ makes $a_h$ symmetric under $\theta_A\leftrightarrow\theta_B$, and nonnegativity of the Markov gap at large $L/\epsilon$ requires $a_h\geq 0$ for all angles. The T-junction of Fig.~\ref{fig:tripartition}(b) corresponds to the special case in which one region occupies a half-plane and the other two are quadrants.

The coefficient $a_h$ splits into a reflected-entropy contribution and a mutual-information contribution. If we write the corner logarithm of a region with opening angle $\theta$ as $-a(\theta)\log(L/\epsilon)$ and use $a(2\pi-\theta)=a(\theta)$ and $a(\pi)=0$, Eq.~\eqref{eq:markov-gap-log-scaling} yields
\begin{equation}
  a_h=s_R+a(\theta_A)+a(\theta_B)-a(\theta_C),
  \label{eq:ah-decomposition}
\end{equation}
where $s_R(\theta_A,\theta_B,\theta_C)$ is the $\log(L/\epsilon)$ coefficient of $S_R(A{:}B)$. The known Dirac corner function fixes the mutual-information term $a(\theta_A)+a(\theta_B)-a(\theta_C)$ for all angles~\cite{casini2009entanglement}. 
When $C$ occupies a half-plane ($\theta_C=\pi$), it equals $a(\theta_A)+a(\pi-\theta_A)$, reducing to $2a(\pi/2)$ for the T junction in Fig.~\ref{fig:tripartition}(b). When $A$ occupies a half-plane ($\theta_A=\pi$), it equals $a(\theta_B)-a(\pi-\theta_B)$, which vanishes at the T-junction so that the logarithm in $h(A{:}B)$ comes entirely from $s_R$. 
This case shows that the small-angle divergence of $S_R$ is in general not canceled by the mutual information.
In the narrow-wedge limit $\theta_A=\theta_B=\theta\to 0$, the coefficient diverges as $a_h\simeq\mu_{\mathrm{adj}}/\theta$, where $\mu_{\mathrm{adj}}$ is the coefficient of $L/w$ in the Markov gap of two adjacent strips of width $w$ and length $L$ (Appendix~\ref{app:small-angle}).

Unlike bipartite entanglement, the Markov gap does not contain the nonuniversal $O(L)$ contribution because pairwise entanglement does not contribute to the Markov gap. Thus, the $\log(L/\epsilon)$ term is the leading behavior of the Markov gap.
The coefficient of the logarithmic term has an angle dependence that diverges as $1/\theta$ when any of the three angles goes to zero, similar to the corner entropy contribution.
In a gapped phase, the correlation length serves as a cutoff, giving a constant independent of the system size~\cite{siva2022ungappable,Liu2022Vertex}.

\begin{figure}[h]
    \centering
\includegraphics[width=1.0\linewidth]{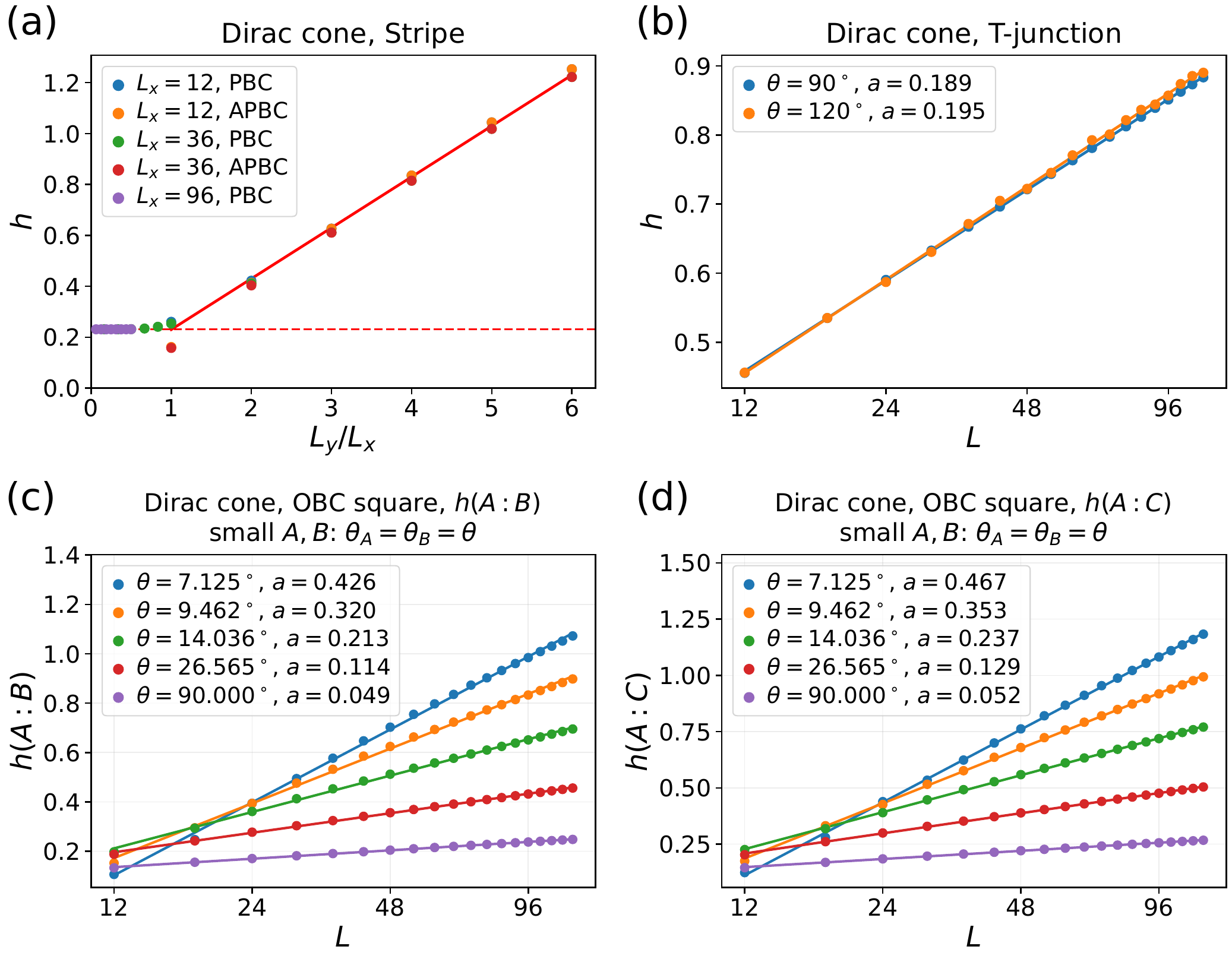}
\caption{
(a) The Markov gap $h(A:B)$ versus $L_y/L_x$ for a Dirac cone at several values of $L_x$ in the strip geometry of Fig.~\ref{fig:tripartition}(a). Results for different $L_x$ collapse onto two universal curves, one for periodic boundary conditions (PBC) and one for antiperiodic boundary conditions (APBC). Dots show numerical data. The red reference line shows $h = 0.200L_y/L_x + 0.03$, and the dashed horizontal line corresponds to the Markov gap $\frac{1}{3}\log(2)$. The Markov gap grows linearly with $L_y/L_x$ for large $L_y/L_x$ and approaches $c/3\log(2)$ (PBC) or zero (APBC) for small $L_y/L_x$. (b)--(d) The Markov gap in the T-junction geometry with $L_y=L_x$. In (b), we use periodic boundary conditions [Fig.~\ref{fig:tripartition}(c)] and different angles $\theta_A=\theta_B=\theta$. The fitted coefficient includes the contributions of four junctions.
Panels (c) and (d) show the system-size dependence of $h(A:B)$ and $h(A:C)$, respectively, with open boundary conditions [Fig.~\ref{fig:tripartition}(d)] and small angles. In (b)–(d), straight lines are linear fits to $h = a\ln L + b$; each legend gives the angle and fitted slope $a$. The coefficient grows approximately as $1/\theta$. 
}
\label{fig:Dirac_cone}
\end{figure}

To test these predictions numerically, we study a lattice realization of a Dirac cone~\cite{Liu2022Vertex} described by
\begin{align}
    H=&\sum_{i}(m+2r)(c^\dagger_{i,1} c_{i,1}-c^\dagger_{i,2} c_{i,2})\nonumber\\
    +&\frac{rt}{2}(c^\dagger_{i,1}c_{i+\hat{x},1}-c^\dagger_{i,2}c_{i+\hat{x},2})\nonumber\\
    +&\frac{rt}{2}(c^\dagger_{i,1}c_{i+\hat{y},1}-c^\dagger_{i,2}c_{i+\hat{y},2})\nonumber\\
    +&\frac{t}{2}(-ic^\dagger_{i,1}c_{i+\hat{x},2}-ic^\dagger_{i,2}c_{i+\hat{x},1})\nonumber\\
    +&\frac{t}{2}(-c^\dagger_{i,1}c_{i+\hat{y},2}+c^\dagger_{i,2}c_{i+\hat{y},1})+\mathrm{h.c.},
    \label{eq:Dirac_lattice}
\end{align}
where $1$ and $2$ label the two sublattices. Its dispersion is 
\begin{align}
E=\pm t\sqrt{\sin^2 k_x+\sin^2 k_y+(m+r(2-\cos k_x-\cos k_y))^2},
\end{align}
which hosts a single gapless Dirac point at $\mathbf{k}=(0,0)$ for $m=0$, $r=2$, and $t=1$. Figure~\ref{fig:Dirac_cone}(a) shows the strip-geometry results: for $L_y\gtrsim L_x$, $h(A{:}B)$ grows linearly with $L_y/L_x$ with slope $\mu_D\approx 0.20$ (distinct from $\frac{1}{3}\log 2\approx 0.231$), while for small $L_y/L_x$ it approaches $\frac{1}{3}\log 2$ under periodic boundary conditions and $0$ under antiperiodic boundary conditions, confirming our analytical scaling picture.

Figures~\ref{fig:Dirac_cone}(b)--(d) show the T-junction results, which are well fit by logarithmic growth with system size $L$, matching the CFT junction prediction. The periodic geometry of Fig.~\ref{fig:tripartition}(c) contains four junctions; the fitted slopes in Fig.~\ref{fig:Dirac_cone}(b) correspond to $a_h\approx 0.189/4\approx 0.047$ for $\theta=90^\circ$ and $a_h\approx 0.195/4\approx 0.049$ for $\theta=120^\circ$. The single junction of the open geometry [Fig.~\ref{fig:tripartition}(d)] yields $a_h\approx 0.049$ at $\theta=90^\circ$ [Fig.~\ref{fig:Dirac_cone}(c)], agreeing with the periodic result and confirming that the leading term is the sum of the contributions from individual junctions. For narrow wedges, the slopes fitted from $h(A{:}B)$ and $h(A{:}C)$ scale approximately as $1/\theta$ [Figs.~\ref{fig:Dirac_cone}(c) and~\ref{fig:Dirac_cone}(d)], consistent with the general CFT argument in the previous section and the strip-to-wedge derivation in Appendix~\ref{app:small-angle}.

\section{Markov gap of fermions with quadratic band touching}

Next, we consider a quadratic band touching, which shares the Dirac cone's scale invariance—producing the same large-$L_y/L_x$ strip scaling and logarithmic junction scaling—but differs qualitatively at small $L_y/L_x$ because its $2\pi$ Berry phase renders the $k_y=0$ channel unentangled. Near one valley of AB-stacked bilayer graphene~\cite{McCann2006}, the low-energy Hamiltonian is
\begin{align}
  H=(k_x^2-k_y^2)\sigma_x+2k_xk_y\sigma_y,
  \label{eq:quadratic_Ha}
\end{align}
with spectrum $E(\mathbf{k})=\pm(k_x^2+k_y^2)$. Writing $k_x+ik_y=ke^{i\phi}$, the pseudospin winds as $e^{2i\phi}$, so the band-touching point carries a Berry phase of $2\pi$ rather than the $\pi$ Berry phase of a Dirac cone~\cite{sun2009quadratic,novoselov2006bilayer}.

For the strip geometry, as in the Dirac case, the reduced density matrix and its canonical purification factorize into different $k_y$ sectors, and $h_Q=\sum_{k_y} f_Q(|k_y|L_x)$.
The key distinction from the Dirac fermion appears in the $k_y=0$ channel. For a Dirac cone, the occupied-band projector jumps discontinuously across $k_x=0$, generating long-range correlations and a constant value of the tripartite entanglement. For the QBT, by contrast, the pseudospin winding $e^{2i\phi}$ takes the same value at $\phi=0$ and $\phi=\pi$, so the occupied-band projector $P_-(k_x,0)=(1-\sigma_x)/2$ is independent of $k_x$. 
The $k_y=0$ channel does not contribute to tripartite entanglement~\cite{chen2015scaling}.
For modes with small but nonzero $k_y$, the rapid variation of the pseudospin near $k_x=0$ results in a long correlation length $\xi_x\sim 1/|k_y|$. For $L_y\gg L_x$, the momentum sum approaches an integral and yields $h(A:B)\simeq \mu_Q L_y/L_x$, with $\mu_Q=\frac{1}{\pi}\int_0^\infty dz\,f_Q(z)$ independent of the boundary twist $\eta$ to leading order. For $L_y\ll L_x$, every $k_y\neq 0$ mode is exponentially suppressed, and because the $k_y=0$ mode contributes nothing, $h(A,B)\simeq 0$ for both periodic and antiperiodic boundary conditions.

Although the QBT breaks Lorentz invariance—so the relativistic radial quantization of Sec.~\ref{sec:field-theory-markov-gap} does not apply directly—the logarithmic junction scaling requires only scale invariance. For free fermions, the Markov gap is a functional of the ground-state correlation matrix, which transforms covariantly under spatial dilatations because the filled-band projector depends solely on the direction of $\mathbf{k}$. Every radial scale between $\epsilon$ and $L$ therefore contributes equally, giving
\begin{equation}
  h(A{:}B)=a_h^{\mathrm{QBT}}\log\frac{L}{\epsilon}+O(1).
\end{equation}
The decomposition in Eq.~\eqref{eq:ah-decomposition} still holds using the QBT corner functions and $s_R$, but their values differ from those for the Dirac fermion.

To test these predictions numerically, we study the lattice Hamiltonian
\begin{align}
    H=&-t\sum_{i}\Big[\psi^\dagger_i\sigma_x\psi_{i+\hat{y}}-\psi^\dagger_i\sigma_x\psi_{i+\hat{x}}\nonumber\\
    &+\frac{1}{2}\big(\psi^\dagger_{i}\sigma_y\psi_{i+\hat{x}-\hat{y}}-\psi^\dagger_{i}\sigma_y\psi_{i+\hat{x}+\hat{y}}\big)+\mathrm{h.c.}\Big]+H_W,\\
    H_W=&M\sum_{i}\Big[5\psi_i^\dagger\sigma_z\psi_i+\Big(-2\psi_i^\dagger\sigma_z\psi_{i+\hat{x}}-2\psi_i^\dagger\sigma_z\psi_{i+\hat{y}}\nonumber\\
    &+\frac{1}{4}\psi_i^\dagger\sigma_z\psi_{i+2\hat{x}}+\frac{1}{4}\psi_i^\dagger\sigma_z\psi_{i+2\hat{y}}\nonumber\\
    &+\frac{1}{2}\psi_i^\dagger\sigma_z\psi_{i+\hat{x}+\hat{y}}+\frac{1}{2}\psi_i^\dagger\sigma_z\psi_{i+\hat{x}-\hat{y}}+\mathrm{h.c.}\Big)\Big],
\end{align}
with $t=1$, $M=1$, and $\psi_i^\dagger=(a_i^\dagger,b_i^\dagger)$ on the two sublattices. In momentum space, this gives
\begin{equation}
\begin{aligned}
  H(\mathbf{k})={}&2t(\cos k_x-\cos k_y)\sigma_x-2t\sin k_x\sin k_y\,\sigma_y\\
  &+M(2-\cos k_x-\cos k_y)^2\sigma_z.
\end{aligned}
  \label{eq:QBT-bloch}
\end{equation}
The Wilson-mass term $H_W$ gaps out the band touching at $\mathbf{k}=(\pi,\pi)$ while preserving the quadratic band-touching point at $\mathbf{k}=(0,0)$, where $H_W\sim Mk^4/4$ vanishes quartically and recovers Eq.~\eqref{eq:quadratic_Ha} up to an overall factor of $-t$.

\begin{figure}[h]
    \centering
    \includegraphics[width=1.0\linewidth]{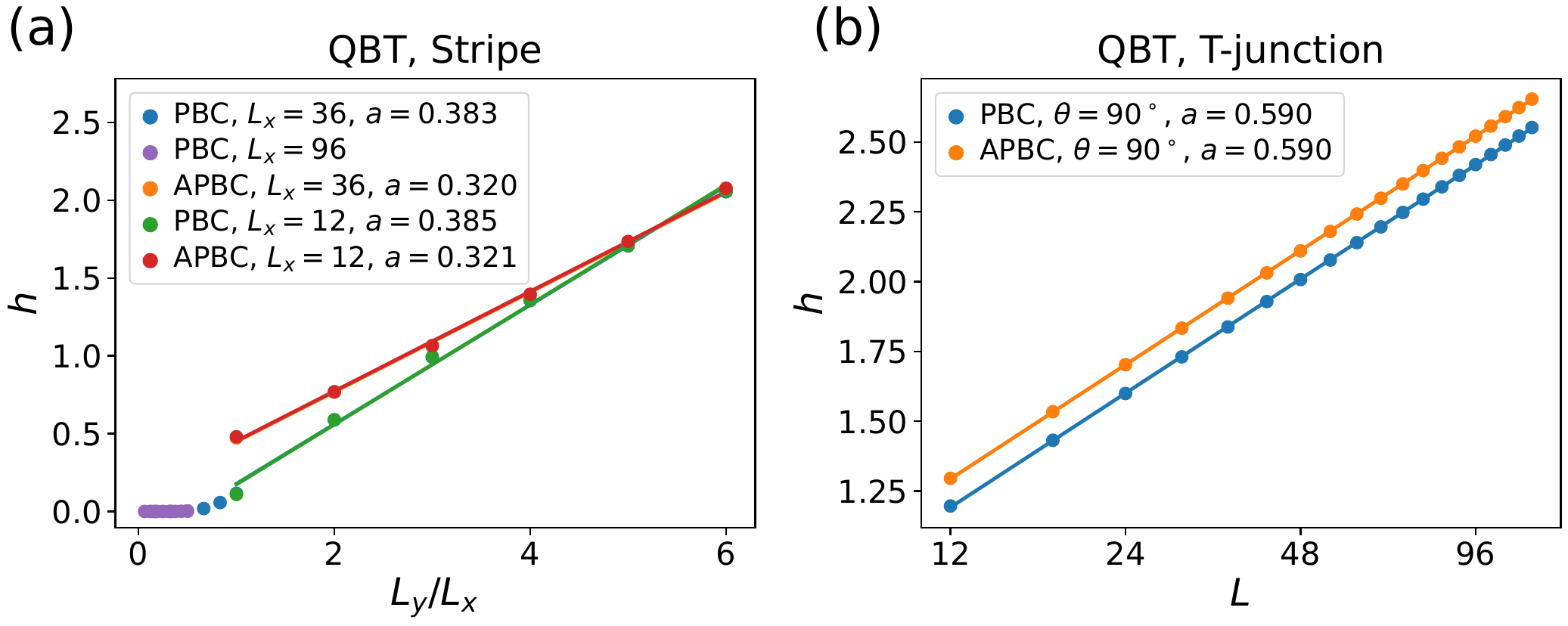}
    \caption{System-size dependence of the Markov gap $h(A{:}B)$ for the quadratic band touching: (a) strip geometry and (b) T-junction geometry with $L_y=L_x$. In~(a), the data grow linearly with $L_y/L_x$ at large aspect ratios, as indicated by the straight lines, and vanish at small $L_y/L_x$ for both boundary conditions. In~(b), the data are well described by a logarithm of the system size. The slope $a$ includes all four junctions.}
    \label{fig:QBT}
\end{figure}

Figure~\ref{fig:QBT} confirms these predictions. In the strip geometry [Fig.~\ref{fig:QBT}(a)], the Markov gap grows linearly with $L_y/L_x$ for $L_y\gtrsim L_x$ and vanishes at small $L_y/L_x$ for both periodic and antiperiodic boundary conditions, in sharp contrast to the Dirac cone. In the T-junction geometry [Fig.~\ref{fig:QBT}(b)], the data are well described by a linear fit in $\log(L)$ with a slope of $0.590$ for both boundary conditions, corresponding to $a_h^{\mathrm{QBT}}\approx 0.15$ per junction—roughly three times the slope of the Dirac fermion.

\section{Markov gap in the presence of a Fermi surface}

Unlike a Dirac cone or a quadratic band touching, a Fermi surface hosts an extensive number of gapless one-dimensional channels~\cite{swingle2010entanglement}, causing the Markov gap to scale linearly with system size in both the strip and T-junction geometries. 
The coefficient of the linear term can be easily computed; it depends on the shape of the Fermi surface and the geometry of the real-space partition. 
In the strip geometry, the momentum decomposition of Sec.~\ref{Dirac} applies directly. 
A channel at fixed $k_y$ is gapless if and only if the line of constant $k_y$ intersects the Fermi surface, which now occurs for an extensive range of transverse momenta~\cite{murciano2020dimensional}. At low energies, each pair of Fermi points in such a channel forms a $c=1$ one-dimensional fermion, independent of the Fermi-surface curvature and local Fermi momentum $k_x^F(k_y)$. With periodic boundary conditions along $x$, each pair of Fermi points contributes the universal value $\frac{1}{3}\log 2$~\cite{zou2021universal}. Summing over all gapless channels gives
\begin{align}
    h(A{:}B)=\frac{\nu}{3}\log(2)L,
    \label{eq:FS_strip}
\end{align}
where $\nu$ is a geometric factor that counts the number of 1D channels. It can be written as an integral over the Fermi surface using the normal vector $\boldsymbol{n}_k$ and the Fermi surface area $dS_k$ 
\begin{align}
    \nu=\frac{1}{4\pi}\oint_{\mathrm{FS}} dS_k\,|\boldsymbol{n}_k\cdot \hat{y}|.
\end{align}

Note that the Markov gap is linear in system size, consistent with $O(L)$ gapless modes on the Fermi surface. The $O(L\log(L))$ contribution to bipartite entanglement is completely canceled when computing the Markov gap.
The same channel-counting argument applies to the T-junction geometry. The contribution of a Fermi-surface patch to the Markov gap is the same as the average contribution from 1D chains in the normal direction of the patch.
Each gapless mode on the Fermi surface gives an $O(1)$ contribution, resulting in an $O(L)$ Markov gap in the T-junction geometry.

\begin{figure}[h]
    \centering
    \includegraphics[width=1.0\linewidth]{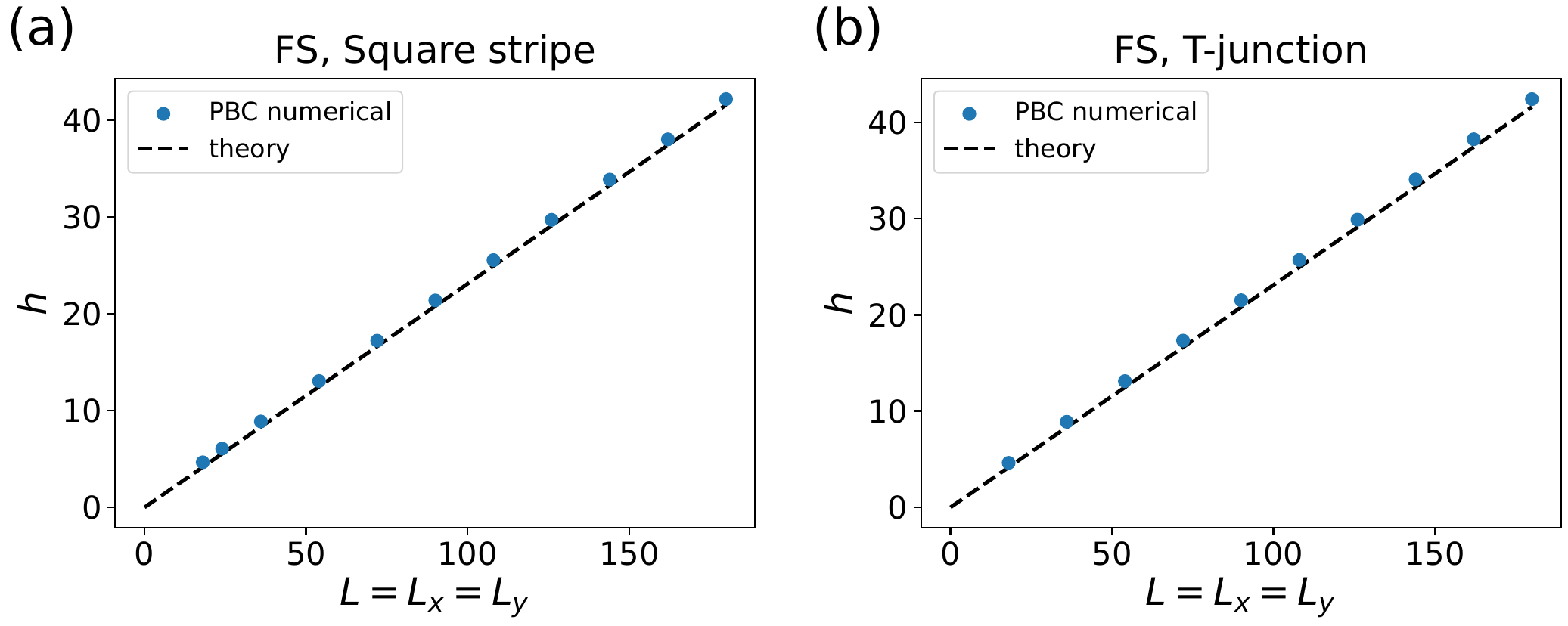}
    \caption{System-size dependence of the Markov gap $h(A{:}B)$ for a two-dimensional Fermi surface: (a) strip geometry with $L_x=L_y$ and (b) T-junction geometry. Dashed lines show the analytical predictions (with no fitting parameters).}
    \label{fig:Fermi_surface}
\end{figure}

To test these predictions numerically, we study the square-lattice tight-binding model
\begin{align}
    H=-t\sum_{\langle ij\rangle}c^\dagger_i c_j-\mu\sum_{i}c^\dagger_ic_i.
    \label{eq:FS_lattice}
\end{align}
Figure~\ref{fig:Fermi_surface} shows the resulting Markov gap in both geometries. In both the strip and T-junction partitions, $h(A{:}B)$ grows linearly with system size and agrees with the parameter-free analytical predictions (dashed lines), given by Eq.~\eqref{eq:FS_strip} for the strip geometry. Small residual deviations arise from finite-$L_x$ corrections due to channels near the edges of the Fermi-surface projection where $k_x^F(k_y)L_x\lesssim 1$ has not yet reached the universal one-dimensional limit. As expected from the $O(1)$ shift in $N_{\mathrm{ch}}$, the results are also nearly independent of the boundary condition.

\section{Discussion and conclusion}

In this work, we show that the Markov gap, a tripartite entanglement measure, detects the number of gapless modes and the different universality classes of gapless free-fermion theories.
For both Dirac fermions and quadratic band touchings, the Markov gap $h(A:B)$ is a universal function of $L_y/L_x$ when $A,B,C$ are three vertical strips of height $L_y$ and total width $L_x$ and scales as $\log(L)$ in the T-junction geometry. In both geometries, the scaling functions are universal and differ between Dirac fermions and quadratic band touchings. 
In the presence of a Fermi surface, the $O(L)$ gapless modes give an $O(L)$ Markov gap in both the T-junction and strip geometries.

Although we have not discussed other tripartite entanglement measures in detail, the general argument in Sec.~\ref{sec:field-theory-markov-gap} suggests that R\'enyi-n genuine multientropy and other tripartite entanglement measures constructed from polynomial invariants have the same scaling with system size, although the scaling functions and coefficients differ among measures.

These results open several concrete directions for future work. First, our replica-defect analysis relies on scale invariance rather than free-fermion solvability, so universal logarithmic junction scaling should extend directly to interacting $(2+1)$-dimensional critical points—such as Wilson--Fisher or Gross--Neveu--Yukawa CFTs—and provide a new probe of non-Fermi liquids. Second, because the replica-indexed combination $h_{m,n}$ cancels two-body entanglement for every $(m,n)$, its $m=n=2$ special case—the R\'enyi-2 genuine multi-entropy—avoids analytic continuation and offers a practical diagnostic for quantum Monte Carlo~\cite{Hastings2010} and tensor-network simulations of interacting systems~\cite{harper2025critical}.

\section{Acknowledgment}

Z.D. acknowledges a helpful discussion with Ruihua Fan. Z.D. is supported by startup funds at the University of Pittsburgh. This research was supported in part by the University of Pittsburgh Center for Research Computing through the resources provided.

\bibliography{ref}

\newpage
\onecolumngrid

\appendix

\section{Small-angle divergence of the Markov gap}
\label{app:small-angle}

In this appendix, we derive the $1/\theta$ small-angle divergence of the logarithmic Markov-gap coefficient $a_h(\theta)$ in a $(2+1)$-dimensional CFT by mapping narrow wedges onto adjacent planar strips, and we verify the predicted prefactor numerically for a massless Dirac fermion.

Consider a $(2+1)$-dimensional CFT on a disk of radius $R$, partitioned into three angular sectors: $A\,(0<\phi<\theta_A)$, $B\,(\theta_A<\phi<\theta_A+\theta_B)$, and $C\,(\theta_A+\theta_B<\phi<2\pi)$. We focus on the symmetric partition $\theta_A=\theta_B\equiv\theta$ and $\theta_C=2\pi-2\theta$, and write $a_h(\theta)\equiv a_h(\theta,\theta,2\pi-2\theta)$ for the coefficient of $\log(R/\epsilon)$ in $h(A{:}B)=S_R(A{:}B)-I(A{:}B)$.

\subsection{Mutual information}

For a sector of opening angle $\varphi$, the entanglement entropy scales as
\begin{equation}
  S(\varphi)=\alpha\frac{2R}{\epsilon}-a(\varphi)\log\frac{R}{\epsilon}+O(1),
\end{equation}
where $\epsilon$ is a short-distance cutoff and $a(\varphi)$ is the universal corner function. We omit the boundary-corner logarithms where the radial cuts meet the edge of the disk~\cite{berthiere2019relating}, because only two regions meet at those points and their contributions cancel in the Markov gap. Purity requires $a(\varphi)=a(2\pi-\varphi)$, and in the small-angle limit~\cite{Casini2007},
\begin{equation}
  a(\varphi)=\frac{\kappa}{\varphi}+O(\varphi),\qquad\varphi\to 0,
  \label{eq:kappa}
\end{equation}
where $\kappa$ is a universal CFT constant. For $\theta_A=\theta_B=\theta$, the union $AB$ is a sector of angle $2\theta$, giving
\begin{equation}
\begin{aligned}
  I(A{:}B)&=2S(\theta)-S(2\theta)\\
  &=2\alpha\frac{R}{\epsilon}+\left[-2a(\theta)+a(2\theta)\right]\log\frac{R}{\epsilon}+O(1).
\end{aligned}
  \label{eq:I-sector}
\end{equation}
Substituting Eq.~\eqref{eq:kappa} yields $-2a(\theta)+a(2\theta)=-\frac{3\kappa}{2\theta}+O(\theta)$, and hence
\begin{equation}
  I(A{:}B)=2\alpha\frac{R}{\epsilon}-\frac{3\kappa}{2\theta}\log\frac{R}{\epsilon}+O(1),\qquad\theta\to 0.
\end{equation}

\subsection{Reflected entropy and the replica-defect junction}

From the two-parameter replica construction of Sec.~\ref{sec:field-theory-markov-gap}~\cite{dutta2021canonical}, we obtain the $n$th R\'enyi reflected entropy
\begin{equation}
  S_R^{(n)}(A{:}B)=\frac{1}{1-n}\lim_{m\to 1}\log R_{n,m},
  \label{eq:SR-renyi}
\end{equation}
with $R_{n,m}$ defined in Eq.~\eqref{eq:Rnm}, where $m$ is initially an even integer preparing the canonical purification and $n$ is the R\'enyi index. In the replicated theory, regions $A$, $B$, and $C$ carry permutations $g_A$, $g_B$, and $\mathrm{id}$, respectively, so the three radial interfaces host twist defect lines labeled by the relative permutations $g_A^{-1}g_B$, $g_B^{-1}$, and $g_A$. These three defect lines meet at the center of the disk to form a scale-invariant defect junction whose scaling dimension contributes a logarithm to the reflected entropy:
\begin{equation}
  S_R(A{:}B)=2\alpha\frac{R}{\epsilon}+s_R(\theta_A,\theta_B,\theta_C)\log\frac{R}{\epsilon}+O(1).
  \label{eq:SR-sector}
\end{equation}
Here $s_R$ is independent junction data of the replicated theory and is not fixed by the corner function $a(\theta)$. Combining Eqs.~\eqref{eq:I-sector} and~\eqref{eq:SR-sector} cancels the shared-interface area law and leaves
\begin{equation}
  h(A{:}B)=a_h(\theta)\log\frac{R}{\epsilon}+O(1),
\end{equation}
with $a_h(\theta)=s_R(\theta,\theta,2\pi-2\theta)+2a(\theta)-a(2\theta)$, matching Eq.~\eqref{eq:ah-decomposition}. Thus, canceling the area law does not cancel the universal defect-junction logarithm.

\subsection{Mapping the narrow wedge to adjacent strips}

We obtain the small-angle behavior by mapping each radial shell onto a planar strip geometry. At radius $r$, introducing the transverse coordinate $y=r\phi$ maps a shell of thickness $dr$ onto two equal adjacent strips of widths $w_A=w_B=r\theta$ and longitudinal length $dr$, arranged locally as $C\,|\,A\,|\,B\,|\,C$.

For a single planar strip of width $w$ and length $L\gg w$, the entanglement entropy behaves as $S_{\mathrm{strip}}(w)=2\alpha\frac{L}{\epsilon}-\kappa\frac{L}{w}+\cdots$~\cite{Casini2007,witczak2017cornering}, so the mutual information of two equal adjacent strips is
\begin{equation}
  I_{\mathrm{adj}}(A{:}B)=2\alpha\frac{L}{\epsilon}-\frac{3\kappa}{2}\frac{L}{w}+\cdots.
\end{equation}
Writing the corresponding reflected entropy as $S_{R,\mathrm{adj}}(A{:}B)=2\alpha\frac{L}{\epsilon}-\kappa_R^{\mathrm{adj}}\frac{L}{w}+\cdots$, the planar Markov gap takes the form
\begin{equation}
  h_{\mathrm{adj}}(A{:}B)=\mu_{\mathrm{adj}}\frac{L}{w}+\cdots,
  \qquad
  \mu_{\mathrm{adj}}\equiv\frac{3\kappa}{2}-\kappa_R^{\mathrm{adj}}.
  \label{eq:h-adj}
\end{equation}
Nonnegativity ($S_R\geq I$) requires $\mu_{\mathrm{adj}}\geq 0$ whenever this term governs the large-$L/w$ limit. Substituting $L\to dr$ and $w\to r\theta$ into Eq.~\eqref{eq:h-adj} gives the radial-shell contribution $dh(A{:}B)=\frac{\mu_{\mathrm{adj}}}{\theta}\frac{dr}{r}$. Integrating over radial scales yields
\begin{equation}
  h(A{:}B)=\frac{\mu_{\mathrm{adj}}}{\theta}\log\frac{R}{\epsilon}+O(1),\qquad\theta\to 0,
  \label{eq:small-angle}
\end{equation}
or equivalently $a_h(\theta)=\mu_{\mathrm{adj}}/\theta+O(1)$. While the area-law terms cancel between $S_R$ and $I$, the $1/\theta$ divergence vanishes only if $\kappa_R^{\mathrm{adj}}=\frac{3\kappa}{2}$ ($\mu_{\mathrm{adj}}=0$), an equality not enforced by conformal symmetry. Any nonzero planar-strip Markov gap therefore produces a $1/\theta$ divergence in the scaling window $\epsilon/R\ll\theta\ll 1$, cut off at microscopic scales when the physical wedge width satisfies $R\theta\lesssim\epsilon$.




\end{document}